\documentclass[aps,prl,reprint,superscriptaddress,amsmath,amssymb]{revtex4-2}
\usepackage{graphicx}
\usepackage{bm,bbm}
\usepackage[colorlinks=true,linkcolor=blue,citecolor=blue,urlcolor=blue]{hyperref}
\graphicspath{{figs/}}

\newcommand{\ket}[1]{|#1\rangle}
\newcommand{\bra}[1]{\langle #1|}
\newcommand{\braket}[2]{\langle #1|#2\rangle}
\newcommand{\A}{\mathcal{A}}

\begin{document}

\title{Geometric phases controlled by spatial indistinguishability}

\author{Giorgia Comparato}
\affiliation{Dipartimento di Ingegneria, Universit\`a degli Studi di Palermo, Viale delle Scienze, 90128 Palermo, Italy}

\author{Alberto Ferrara}
\affiliation{Dipartimento di Ingegneria, Universit\`a degli Studi di Palermo, Viale delle Scienze, 90128 Palermo, Italy}

\author{Enrico Russo}
\affiliation{Dipartimento di Ingegneria, Universit\`a degli Studi di Palermo, Viale delle Scienze, 90128 Palermo, Italy}
\affiliation{University San Pablo-CEU, CEU Universities, Department of Applied Mathematics and Data Science, Campus de Moncloa, C/Julián Romea 23 28003, Madrid, Spain}

\author{Farzam Nosrati}
\affiliation{Dipartimento di Ingegneria, Universit\`a degli Studi di Palermo, Viale delle Scienze, 90128 Palermo, Italy}
\affiliation{IMDEA Networks Institute, Madrid, Spain}
\affiliation{Nexus for Quantum Technologies, University of Ottawa, K1N 5N6, Ottawa, ON, Canada}

\author{Rosario Lo Franco}
\affiliation{Dipartimento di Ingegneria, Universit\`a degli Studi di Palermo, Viale delle Scienze, 90128 Palermo, Italy}

\date{\today}

\begin{abstract}
The best-known geometric signature of quantum statistics, the exchange phase, is fixed at $0$ or $\pi$ and requires the particles to be swapped. We show that the degree of spatial indistinguishability of two identical particles enters their geometric phase continuously, with no exchange or braiding. An exact decomposition shows that the spatial overlap $x$ and the statistics $\eta=\pm1$ fix the weights with which the exchange-symmetric and antisymmetric internal sectors carry the Berry connection. For qubits under collective cyclic evolutions this gives a universal law: the geometric phase of distinguishable particles is rescaled by $(1+\eta x)/(1+\eta x\mu)$, $\mu$ being the internal overlap, so bosons enhance it and fermions quench it. 
Noncyclic phases, acquired when the internal states of both particles are rotated by an angle $\Omega$, probe two-body exchange correlations invisible to any one-body measurement and develop topological singularities whose position is set by $x$: a unit-winding vortex at $x=\mu$ for fermions and a nodal line $x=\cot^2(\Omega/2)$ for orthogonally polarized bosons.
These yield calibration-free indistinguishability meters, a witness of exchange symmetry, and rotation sensing that is enhanced by bosonic and suppressed by fermionic overlap. We propose a linear-optics implementation.
\end{abstract}

\maketitle

\textit{Introduction}---Geometric phases are holonomies of quantum states transported along closed or open paths~\cite{Berry1984,Aharonov1987,Samuel1988,Pancharatnam1956,Mukunda1993}. They are gauge invariant, depending only on the path in projective Hilbert space, and are measured interferometrically. For identical particles the most familiar geometric object is the exchange phase: Berry and Robbins geometrized the spin-statistics sign on the configuration space of indistinguishable particles~\cite{Berry1997}. Its consequences have long been probed indirectly, through spectroscopic tests of the symmetrization postulate in atoms, molecules and photons~\cite{Deilamian1995,deAngelis1996,Hilborn1996,Modugno1998,English2010} and through the statistics-controlled suppression of ultracold chemical reactions~\cite{Ospelkaus2010}, and the exchange phase of photons has recently been observed directly~\cite{Tschernig2021,Wang2022}. In three dimensions it is quantized, $0$ for bosons and $\pi$ for fermions, and it is the phase of a physical permutation.

Two further lines connect geometry with indistinguishability. In multiphoton interference, collective phases of the internal states---Bargmann invariants---govern the output statistics of partially distinguishable photons~\cite{Menssen2017,Shchesnovich2015,Shchesnovich2018,Jones2020,Gebhart2023}. In two-particle holonomies, the geometric phase depends on entanglement~\cite{Sjoqvist2000,Hessmo2000,Milman2003,Loredo2014}, and two-photon Pancharatnam phases have been measured since the 1990s~\cite{Kwiat1991,Brendel1995}. Meanwhile, spatial indistinguishability---the controllable overlap of the wave functions of identical particles---has become an operational resource for entanglement generation, teleportation, distillation and noise protection~\cite{LoFranco2018,Compagno2018,Nosrati2020,Sun2020,Barros2020,Piccolini2023,Nosrati2024,Piccolini2024,Piccolini2026RMP}. The converse question has remained open: \emph{does the amount of spatial indistinguishability itself enter the geometric phase of identical particles, continuously and without any exchange?}

Here we show that it does, and that the dependence is universal, statistics-sensitive and topologically structured. We derive an exact sector decomposition of the two-particle Berry connection [Eq.~\eqref{eq:connection}], from which a universal rescaling law follows for collective qubit loops [Eq.~\eqref{eq:Rlaw}]. Noncyclic phases develop vortices and nodal lines whose positions are fixed by the overlap [Eqs.~\eqref{eq:cpi}--\eqref{eq:nodal}]. We then turn these features into sensing protocols and propose a photonic experiment.

\textit{Sector decomposition.}---Consider two identical particles with single-particle states $\ket{a}=\ket{\varphi}\ket{u}$ and $\ket{b}=\ket{\chi}\ket{v}$, where $\varphi,\chi$ are spatial (orbital) wave functions and $u,v$ internal states. In the first-quantized form equivalent to $a^\dagger_a a^\dagger_b\ket{0}$, the state is
\begin{equation}
\ket{\Psi_\eta}=\frac{\ket{a}\ket{b}+\eta\ket{b}\ket{a}}{\sqrt{2(1+\eta x\mu)}},
\label{eq:state}
\end{equation}
with $x=|\braket{\varphi}{\chi}|^2$, $\mu=|\braket{u}{v}|^2$, and $\eta=+1$ ($-1$) for bosons (fermions). The spatial overlap $x\in[0,1]$ quantifies the spatial indistinguishability controlled by deformation of the wave packets~\cite{LoFranco2018,Piccolini2023}.
Introducing the normalized exchange-symmetric and antisymmetric spatial states $\ket{\Sigma_\pm}\propto\ket{\varphi,\chi}\pm\ket{\chi,\varphi}$ and internal states $\ket{\xi_\pm}\propto\ket{u,v}\pm\ket{v,u}$, a direct expansion gives (Sec.~S1 of Supplemental Material  \cite{SM})
\begin{equation}
\begin{split}
\ket{\Psi_\eta}&=\sqrt{W_+}\,\ket{\Sigma_+}\ket{\xi_{\eta}}+\sqrt{W_-}\,\ket{\Sigma_-}\ket{\xi_{-\eta}},\\
W_\pm&=\frac{(1\pm x)(1\pm\eta\mu)}{2(1+\eta x\mu)},
\end{split}
\label{eq:sectors}
\end{equation}
where $\xi_{\eta}$ denotes $\xi_+$ ($\xi_-$) for $\eta=+1$ ($-1$). The two terms are orthogonal in both factors, so cross terms drop out of $\braket{\Psi_\eta}{d\Psi_\eta}$ and the Berry connection $\A[\psi]=i\braket{\psi}{d\psi}$ is exactly
\begin{equation}
\A_\eta=\sum_{\sigma=\pm}W_\sigma\big(\A[\Sigma_\sigma]+\A[\xi_{\sigma\eta}]\big),
\label{eq:connection}
\end{equation}
for any path of the four single-particle states. The geometric phase of an evolution $t\in[0,T]$ follows in the Pancharatnam--Aharonov--Anandan form $\beta=\arg\braket{\Psi(0)}{\Psi(T)}+\int\A$, which is gauge invariant and reduces to $\oint\A$ for cyclic evolutions~\cite{Aharonov1987,Samuel1988,Mukunda1993}; its geometric picture is given in Sec.~S1 \cite{SM}.
In the no-label approach to identical particles~\cite{LoFranco2016,Compagno2018}, where the statistics is carried by the two-particle amplitude itself, the connection follows in one line without any (anti)symmetrization operator. The whole overlap dependence of the holonomy then comes from the same exchange amplitude that generates entanglement under spatially localized operations~\cite{LoFranco2018} (see Sec.~S1 \cite{SM}).

\begin{figure}[t!]
\includegraphics[width=\columnwidth]{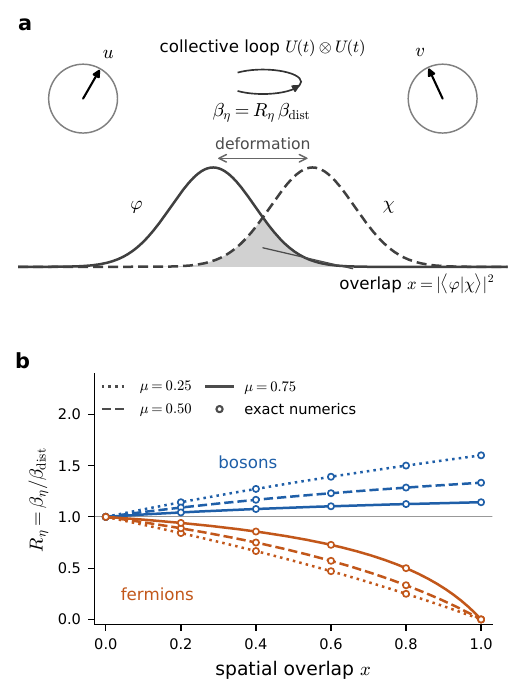}
\caption{(a) Two identical particles with spatial overlap $x$, set by deformation of their wave packets, and internal states $u,v$; a collective cyclic evolution rotates both internal states by the same $U(t)$. (b) Rescaling factor $R_\eta=\beta_\eta/\beta_{\rm dist}$ of Eq.~\eqref{eq:Rlaw} for bosons (blue) and fermions (orange) at internal overlaps $\mu=0.25,0.5,0.75$. Circles: exact numerics, obtained by evolving the (anti)symmetrized state along a non-Abelian closed $SU(2)$ path.}
\label{fig:1}
\end{figure}

Equation~\eqref{eq:connection} carries the central message. The statistics never appears as a phase factor; it fixes, together with the overlaps, the \emph{weights} with which the two exchange sectors carry the holonomy. At $x=0$ the weights reduce to those of a product of orthogonal orbitals and the geometric phase is the sum of single-particle phases, whatever $\eta$. At $x=1$ the spatial state is symmetric and the internal state is projected onto the $\eta$-symmetric sector. In between, $x$ interpolates continuously. No permutation of the particles is involved at any stage, which distinguishes this effect from the exchange phase~\cite{Berry1997,Tschernig2021}.

\begin{figure*}[t!]
\includegraphics[width=\textwidth]{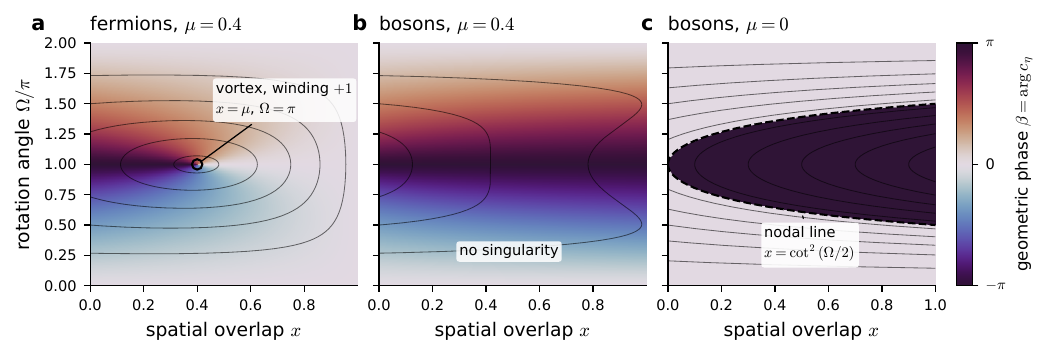}
\caption{Geometric phase $\beta=\arg c_\eta$ of Eq.~\eqref{eq:camp} versus spatial overlap $x$ and rotation angle $\Omega$; black lines are contours of $|c_\eta|=0.1,0.3,\ldots,0.9$. (a) Fermions, $\mu=0.4$: a vortex of winding number $+1$ at $x=\mu$, $\Omega=\pi$. (b) Bosons, $\mu=0.4$: no singularity. (c) Bosons, orthogonal internal states ($\mu=0$): a nodal line $x=\cot^2(\Omega/2)$ (dashed) across which $\beta$ jumps by $\pi$.}
\label{fig:2}
\end{figure*}

Two structural remarks fix the physical setting. First, any one-body (noninteracting) unitary $V\otimes V$ conserves $\braket{a}{b}$, so the total overlap $x\mu$ cannot be changed by noninteracting dynamics; $x$ and $\mu$ are set at preparation, either by spatial deformation of independently prepared particles~\cite{Piccolini2023} or by spatially localized detection~\cite{LoFranco2018,Nosrati2020}. Second, stationary states of noninteracting Hamiltonians are built from orthogonal orbitals, so their adiabatic Berry phases carry no overlap dependence; the effect lives in prepared, nonstationary states and their Aharonov--Anandan and Pancharatnam phases, or in interacting systems. For one-body evolutions generated by $h(t)$ one also has $\A=\mathrm{Tr}[\rho^{(1)}h]\,dt$, where the one-body density matrix $\rho^{(1)}$ contains an exchange coherence proportional to $\eta\braket{a}{b}$; this form extends to $N$ particles through Gram-matrix determinants and permanents (Sec.~S2 \cite{SM}).

Notice that $x$ is the overlap seen by spatially uniform operations, which act identically on the whole wave function and are the ones considered here. Operations that differ between separated regions $X$ probe instead the region-resolved overlaps $\langle\varphi|\Pi_X|\chi\rangle$, with $\Pi_X$ the projector on region $X$. For orthogonal orbitals such as $(\ket{L}\pm\ket{R})/\sqrt2$, with $x=0$, cyclic holonomies then coincide with those of distinguishable particles, but two-body phases remain statistics dependent: with equal internal states, a $2\pi$ internal rotation in $R$ alone returns the pair to itself with phase $\pi$ for fermions and $0$ for bosons, whereas distinguishable particles end in an orthogonal state (Sec.~S2 \cite{SM}). This is in line with spatial indistinguishability defined relative to localized operations~\cite{LoFranco2018,Nosrati2020}.

\textit{Universal law for qubits}---Let the internal states be qubits (spin-$\tfrac12$, photon polarization) driven by a collective evolution, i.e., one generated by the total internal spin $\bm J$ and hence spatially uniform, as opposed to the local operations discussed above: each particle undergoes the unitary $V=\mathbbm{1}_{\rm sp}\otimes U(t)$, $U\in SU(2)$, which rotates its internal state identically everywhere in space and leaves its orbital untouched, so that the pair evolves as $V\otimes V$, written $U(t)\otimes U(t)$ on the internal states [Fig.~\ref{fig:1}(a)]. Then $\A[\Sigma_\pm]=0$; the singlet $\xi_-$ is $SU(2)$ invariant, so $\A[\xi_-]=0$; and the distinguishable pair obeys $ \mathcal{A}_{\rm dist}=\A[u]+\A[v]=\tfrac12(1+\mu)\A[\xi_+]$, since $\ket{u}\ket{v}$ has weight $(1+\mu)/2$ on $\xi_+$. Equation~\eqref{eq:connection} then collapses to
\begin{equation}
\A_\eta=R_\eta \mathcal{A}_{\rm dist},\qquad R_\eta(x,\mu)=\frac{1+\eta x}{1+\eta x\mu},
\label{eq:Rlaw}
\end{equation}
pointwise along \emph{any} path, Abelian or not. For cyclic loops [$U(T)=\pm\mathbbm{1}$] the geometric phase is $\beta_\eta=R_\eta\,\beta_{\rm dist}$, with $\beta_{\rm dist}= \int \mathcal{A}_{\rm dist}$ the phase of the distinguishable pair along the same path. Equivalently, the pair's spin vector is rescaled at fixed direction, $\langle\bm{J}\rangle_\eta=R_\eta\langle\bm{J}\rangle_{\rm dist}$, with $|\langle\bm{J}\rangle_{\rm dist}|=\sqrt{\mu}$. On the sphere of directions to which collective rotations carry the pair's spin, the Berry curvature is therefore that of a monopole of charge $g_\eta=R_\eta\sqrt{\mu}$, which is not quantized and is tuned continuously by the deformation (Sec.~S1 \cite{SM}). For example, two internal Bloch vectors at polar angles $\theta_u,\theta_v$ rotated once about $z$ give
\begin{equation}
\beta_\eta=\pi\,R_\eta(x,\mu)\,(\cos\theta_u+\cos\theta_v)\pmod{2\pi}.
\label{eq:latitude}
\end{equation}

Figure~\ref{fig:1}(b) shows $R_\eta$ together with exact numerics for a non-Abelian $SU(2)$ loop; they agree to within $7\times10^{-6}$. For bosons $1\le R_+\le 2/(1+\mu)$: the bosonic geometric phase is enhanced. For fermions $0\le R_-\le1$: the phase is quenched, and at $x=1$ the pair is locked into the singlet, so the holonomy is trivial for \emph{every} loop. Since ${\rm sgn}(\beta_\eta/\beta_{\rm dist}-1)=\eta$ whenever $0<x$ and $0<\mu<1$, the geometric phase witnesses the exchange symmetry of the spatial degrees of freedom, although these remain hidden: the protocol neither acts on nor resolves them. The effect requires partially distinguishable internal states: for $\mu=1$ the sectors coincide, and for $\mu=0$ the pair carries no net spin. The rescaling is specific to qubits. For $d\ge3$ the antisymmetric internal sector is no longer invariant and Eq.~\eqref{eq:connection} must be used in full (see Sec.~S3 \cite{SM}). For two spin-1 particles with $u=(\sqrt{3/8},\sqrt{3/8},\tfrac12)$ and $v=(1,1,0)/\sqrt2$ in the $J_z$ basis, $\langle J_z\rangle_\eta=(\tfrac58+\tfrac34\eta x)/(1+\tfrac34\eta x)$: the fermionic geometric response to rotations reverses sign at $x=5/6$ (Fig.~S3(a) \cite{SM}). Loops of the orbital states obey the same decomposition. Two Gaussian packets with opposite displacements and momenta, i.e., coherent states $\ket{\pm\alpha}$, carried around their coincidence point acquire $\A_\eta=\A_{\rm dist}\,[\tanh(2|\alpha|^2)]^{\eta}$, i.e., bosonic suppression and fermionic enhancement, the reverse of internal loops (Sec.~S4 \cite{SM}).

\begin{figure}[t!]
\includegraphics[width=\columnwidth]{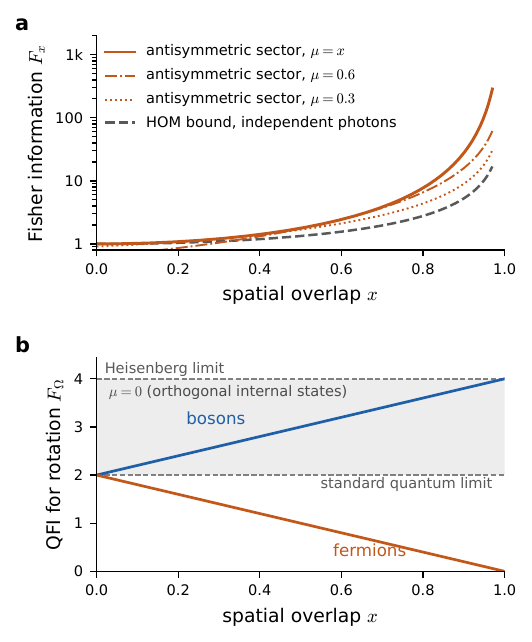}
\caption{(a) Fisher information on the overlap $x$ per detected pair for the $\pi$-rotation geometric readout of the exchange-antisymmetric pair, Eq.~\eqref{eq:Fx}, at $\mu=x$ (solid) and $\mu=0.6,0.3$ (broken), compared with the HOM bound $(1-x^2)^{-1}$ (dashed grey). (b) Quantum Fisher information for a collective rotation, $F_\Omega=2(1+\eta x)$, for orthogonal internal states; dashed lines mark the standard quantum limit and the Heisenberg limit; the bosonic line reproduces Ref.~\cite{Knoll2019}.}
\label{fig:3}
\end{figure}

\textit{Topological phase singularities}---Noncyclic evolutions reveal a sharper structure. Let the collective unitary be a rotation by $\Omega$ about the bisector $\bar{\bm n}$ of the two internal Bloch vectors. We implement it as two $\pi$ rotations about axes perpendicular to $\bar{\bm n}$, the familiar pair of half-wave plates of Pancharatnam phase shifters~\cite{Bhandari1997}. During this sequence the pair's spin stays perpendicular to the rotation axis, so the dynamical phase vanishes identically and $\beta_\eta=\arg c_\eta$ is purely geometric, with $c_\eta=\bra{\Psi_\eta}U_\Omega\otimes U_\Omega\ket{\Psi_\eta}$. From Eq.~\eqref{eq:sectors} (see Sec.~S5 \cite{SM}),
\begin{equation}
c_\eta(x,\Omega)=1-w_\eta\big(1-\cos\Omega+i\kappa\sin\Omega\big),
\label{eq:camp}
\end{equation}
where $w_\eta=(1+\eta x)(1+\mu)/[2(1+\eta x\mu)]$ is the weight of the symmetric internal sector and $\kappa=2\sqrt\mu/(1+\mu)$. At $\Omega=\pi$ the amplitude is real:
\begin{equation}
c_\eta(x,\pi)=-\frac{\mu+\eta x}{1+\eta x\mu}=-\tanh\!\big(\mathrm{artanh}\,\mu+\eta\,\mathrm{artanh}\,x\big),
\label{eq:cpi}
\end{equation}
i.e., minus the expectation value of the internal swap operator. Internal and spatial overlaps thus compose like collinear rapidities, and the statistics sets their relative sign. For fermions $c_-$ changes sign at $x=\mu$: the geometric phase jumps from $\pi$ to $0$ when the spatial overlap crosses the internal one, where the two exchange sectors carry equal weight. Since $\kappa>0$ for $\mu>0$, this zero is isolated in the $(x,\Omega)$ plane and is a phase vortex of winding number $+1$ [Fig.~\ref{fig:2}(a)]. For bosons $c_+(x,\pi)<0$ for all $x$, so no vortex exists for any $\mu>0$ and the winding number is $0$ [Fig.~\ref{fig:2}(b)]. 
Phase singularities of Pancharatnam phases are generic~\cite{Bhandari1997}; what is new here is that their existence is decided by the statistics and their position by the overlap. The winding number cannot change under smooth deformations of the protocol that keep $c_\eta\neq0$ on the encircling loop, so the vortex witnesses exchange antisymmetry topologically.
For orthogonal internal states ($\mu=0$, e.g., $H$ and $V$ photons) $\kappa=0$, $c_\eta$ is real for all $\Omega$, and the vortex opens into a nodal line on which $\beta$ jumps by $\pi$. For bosons it sits at
\begin{equation}
x=\cot^2(\Omega^\ast/2),\qquad \Omega^\ast\in[\pi/2,\pi],
\label{eq:nodal}
\end{equation}
moving from $\Omega^\ast=\pi$ for distinguishable to $\Omega^\ast=\pi/2$ for fully indistinguishable photons [Fig.~\ref{fig:2}(c)]. The position of a topological feature of the geometric phase thus reads out the spatial indistinguishability directly.

\textit{Beyond one-body physics}---Since $\A=\mathrm{Tr}[\rho^{(1)}h]\,dt$ for one-body evolutions, the cyclic law of Eq.~\eqref{eq:Rlaw} has a one-body reading: the exchange coherence $\propto\eta\braket{a}{b}$ of the one-body density matrix rescales the pair's spin. The noncyclic phase is of a different nature, because $c_\eta=\bra{\Psi_\eta}U\otimes U\ket{\Psi_\eta}$ is a two-body correlation that $\rho^{(1)}$ does not fix. Orthogonal internal states make this sharp. For $\mu=0$, $\braket{a}{b}=\braket{\varphi}{\chi}\braket{u}{v}=0$ and the exchange coherence vanishes: $\rho^{(1)}=\ket{a}\!\bra{a}+\ket{b}\!\bra{b}$ is the same for bosons, fermions and distinguishable particles in the same orbitals, and the internal one-body state is maximally mixed for every $x$. No one-body observable---polarization, magnetization, populations or the dynamical phase---can then reveal the overlap or the statistics. Yet the bosonic geometric phase jumps by $\pi$ on the nodal line~\eqref{eq:nodal}, whereas the fermionic phase never jumps and the distinguishable one, $\arg\cos^2(\Omega/2)$, never changes sign (Sec.~S2 \cite{SM}). The geometric phase thus turns exchange correlations of the kind probed by HOM interference into a holonomy with quantized jumps at overlap-controlled positions: the overlap is encoded in \emph{where} the phase jumps, not in an interference contrast.

\textit{Indistinguishability-based quantum sensing}---Three sensing tasks follow. (i) \emph{Measuring the overlap.} Reading $c_\eta(x,\pi)$ with a two-outcome interferometric measurement gives a Fisher information~\cite{Braunstein1994,Paris2009} per detected pair
\begin{equation}
F_x=\frac{1-\mu^2}{(1-x^2)(1+\eta x\mu)^2},
\label{eq:Fx}
\end{equation}
which equals the quantum Fisher information of the time-unresolved internal state $w_\eta\ket{\xi_+}\!\bra{\xi_+}+(1-w_\eta)\ket{\xi_-}\!\bra{\xi_-}$, so the geometric readout is optimal. 
For both statistics $F_x$ contains the factor $(1-x^2)^{-1}$, also reached by Hong--Ou--Mandel (HOM) interference~\cite{Hong1987,Bouchard2021}; its divergence at $x\to1$ is a boundary effect shared by all readouts, and bosons never exceed it (Sec.~S6 \cite{SM}). For the exchange-antisymmetric pair tuned to the vortex, $\mu=x$, Eq.~\eqref{eq:Fx} becomes $F_x=(1-x^2)^{-2}$: the gain $(1-x^2)^{-1}$ over HOM diverges in the regime $x\to1$ relevant to photonic quantum technologies [Fig.~\ref{fig:3}(a)]. It stems from the vanishing fermionic norm $1-x\mu$ as $x,\mu\to1$, where Pauli exclusion forbids the antisymmetric state.
It holds per available overlapping pair. For two independently emitted photons such pairs must be heralded, and the heralding probability brings the total information back to the HOM bound $(1-x^2)^{-1}$, which no time-unresolved measurement can beat (see Sec.~S6 \cite{SM}). For independent sources the practical advantage is instead robustness: the zeros at $x=\mu$ and on the nodal line~\eqref{eq:nodal} do not depend on the interferometric contrast, so the overlap is obtained without calibrating the visibility. (ii) \emph{Witnessing statistics.} The sign of $\beta_\eta/\beta_{\rm dist}-1$, or the presence of a vortex, reveals the effective exchange symmetry seen by the internal degrees of freedom, set by the statistics and by any unmeasured degrees of freedom, for instance the spectral antisymmetry of entangled photon pairs~\cite{Fedrizzi2009}. (iii) \emph{Rotation sensing.} The quantum Fisher information for the rotation angle is $F_\Omega=4\,\mathrm{Var}(\bm J\cdot\bar{\bm n})=4w_\eta(1-w_\eta\kappa^2)$. 
For orthogonal internal states it equals $2(1+\eta x)$ [Fig.~\ref{fig:3}(b)]. For bosons this is the quantum Fisher information derived and measured by Knoll \textit{et al.} for two photons with tunable spatial-mode overlap~\cite{Knoll2019}, which grows from the standard quantum limit $F_\Omega=2$ to the Heisenberg limit $4$ of $\ket{1_H1_V}$~\cite{Mitchell2004}. Here it acquires a geometric meaning and a fermionic counterpart: the same rescaling of the pair's spin that controls the geometric phase controls the metrological power, and fermionic overlap suppresses the sensitivity to zero.

\begin{figure}[t]
\includegraphics[width=\columnwidth]{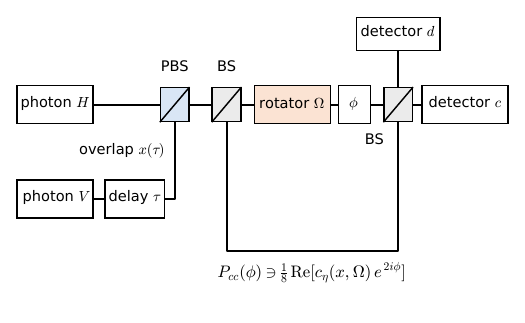}
\caption{Proposed photonic scheme. $H$ and $V$ photons, one delayed by $\tau$, are combined on a polarizing beam splitter (PBS) and share one spatial mode with temporal overlap $x(\tau)$. A Mach--Zehnder interferometer with a polarization rotator $\Omega$ (two half-wave plates) and a phase $\phi$ in one arm reads the geometric amplitude $c_\eta$ from the $2\phi$ Fourier component of the probability $P_{cc}$ of detecting both photons in output $c$.}
\label{fig:4}
\end{figure}

\textit{Photonic implementation}---Photonics is the best-suited platform: polarization is an internal qubit with lossless, passive $SU(2)$ control; a relative delay $\tau$ tunes the temporal-mode overlap $x(\tau)=|\!\int\!\varphi^\ast(t)\chi(t-\tau)\,dt|^2$; and the exchange symmetry of the hidden modes can be engineered. Circuit-QED itinerant photons lack a comparably simple internal qubit. Figure~\ref{fig:4} shows the bosonic $\mu=0$ scheme. Two photons, $H$ and $V$, are combined deterministically on a polarizing beam splitter into one spatial mode, giving $\ket{1_H1_V}$ with overlap $x(\tau)$. 
A closely related configuration has already been realized~\cite{Knoll2019}.
A Mach--Zehnder interferometer contains in one arm the rotator (two half-wave plates, rotation $\Omega$ about the circular axis) and a phase $\phi$. The probability of detecting both photons in output $c$ contains the term $\tfrac18{\rm Re}[c_\eta(x,\Omega)e^{2i\phi}]$ (Sec.~S7 \cite{SM}), so the $2\phi$ Fourier component returns the amplitude and phase of $c_\eta$. Scanning $\Omega$ locates the $\pi$ jump, and $x=\cot^2(\Omega^\ast/2)$. Because the hidden-mode overlap enters linearly when $\mu=0$, the result also holds for mixed temporal states, with $x$ the mean overlap. 
The fermionic vortex requires $\mu>0$ and an exchange-antisymmetric (time, polarization) state. Both are available from HOM interference itself: when photons with polarizations $u,v$ enter the two ports of a beam splitter, antibunched events herald exactly this antisymmetric state, while bunched events herald the symmetric one~\cite{Fedrizzi2009,Sansoni2012,Matthews2013}. Identical half-wave-plate pairs in the two outputs implement $U\otimes U$, and $c_-(x,\pi)=-\langle\sigma_{\bar n}\otimes\sigma_{\bar n}\rangle$ follows from polarization correlations or from two Franson-type interferometers~\cite{Loredo2014}. Electrons in quantum Hall interferometers~\cite{Ji2003,Bocquillon2013} and atoms in optical tweezers~\cite{Kaufman2014} could provide native fermionic and bosonic versions, with the overlap activated by spatially localized detection~\cite{LoFranco2018}.

\textit{Conclusion.}---We have shown that spatial indistinguishability is a continuous geometric control parameter. It weights the exchange sectors of the Berry connection [Eq.~\eqref{eq:connection}], rescales collective qubit holonomies by a universal factor [Eq.~\eqref{eq:Rlaw}], and positions topological singularities of noncyclic phases [Eqs.~\eqref{eq:cpi}--\eqref{eq:nodal}]. Unlike the exchange phase~\cite{Berry1997,Tschernig2021,Wang2022}, the effect needs no permutation, is not quantized, and vanishes continuously as the wave functions separate. Unlike the collective phases of multiphoton interference~\cite{Menssen2017,Shchesnovich2018,Jones2020,Gebhart2023}, where internal-state geometry shapes interference, here the overlap shapes the geometry. The overlap that generates entanglement under spatially localized operations~\cite{LoFranco2018,Nosrati2020} thus also sets the weights of the holonomy, linking to entanglement-dependent and topological two-particle phases~\cite{Milman2003,Loredo2014}. Natural extensions include interacting particles, where overlap enters stationary states and hence adiabatic Berry phases, many-particle Gram-matrix holonomies, non-Abelian holonomies within degenerate exchange sectors, and holonomic gates whose action is switched by deformation.

\textit{Data availability}---There are no publicly available research data or software supporting this manuscript. Requests for further information or data should be sent to the authors.

\textit{Conflicts of interest}---Authors declare no conflict of interest.

\textit{AI use disclosure}---Claude Opus 5.5 (Anthropic) assisted, under the authors' direction, with analytical derivations, numerical checks, figure-generation code, literature and bibliography searches, and drafting and revision of the text. The authors checked all retained derivations, numerical results and references against their own calculations and the cited sources, and take full responsibility for the content.

\bibliography{references_arXiv}

\clearpage
\onecolumngrid
\begin{center}
{\large\bfseries Supplemental Material for ``Geometric phases controlled by spatial indistinguishability''}\\[0.6em]

\end{center}
\vspace{1em}

\setcounter{equation}{0}\setcounter{figure}{0}\setcounter{table}{0}\setcounter{section}{0}
\renewcommand{\theequation}{S\arabic{equation}}
\renewcommand{\thefigure}{S\arabic{figure}}
\renewcommand{\thetable}{S\arabic{table}}
\renewcommand{\thesection}{S\arabic{section}}
\renewcommand{\theHequation}{S\arabic{equation}}
\renewcommand{\theHfigure}{S\arabic{figure}}
\renewcommand{\theHtable}{S\arabic{table}}
\renewcommand{\theHsection}{S\arabic{section}}
\setcounter{secnumdepth}{3}
\makeatletter\renewcommand{\p@section}{}\makeatother

Equation, figure and section numbers without the prefix S refer to the main text; references are numbered as in the main text. Throughout, $\A[\psi]=i\braket{\psi}{d\psi}$, $\hbar=1$, and the geometric phase of an evolution $\ket{\Psi(t)}$, $t\in[0,T]$, is $\beta=\arg\braket{\Psi(0)}{\Psi(T)}+\int_0^T\A$~\cite{Aharonov1987,Samuel1988,Mukunda1993}. For $\ket{\Psi(t)}=V(t)\ket{\Psi(0)}$ with $i\dot V=HV$, the natural gauge gives $\A=\langle H\rangle\,dt$, so $\int\A$ is minus the dynamical phase.

\section{Sector decomposition and the exact connection}\label{sec:sector}

\emph{Geometric picture.} A physical state is a ray: $\ket{\Psi}$ and $e^{i\alpha}\ket{\Psi}$ describe the same state. As the parameters $\lambda$ vary along a closed path, the ray traces a closed loop $C$ in the space of rays (the projective Hilbert space). For a single qubit this space is the Bloch sphere; for the two-particle states considered here it has more dimensions. The vector $\ket{\Psi(\lambda)}$ chosen to represent each ray is fixed only up to a phase, the gauge freedom. Its differential splits into two orthogonal parts,
\begin{equation}
d\ket{\Psi}=\ket{\Psi}\braket{\Psi}{d\Psi}+\big(\mathbbm{1}-\ket{\Psi}\!\bra{\Psi}\big)\,d\ket{\Psi} .
\label{eq:S-split}
\end{equation}
The second part is orthogonal to $\ket{\Psi}$ and moves the ray along $C$. The first is parallel to $\ket{\Psi}$; since $\braket{\Psi}{\Psi}=1$, $\braket{\Psi}{d\Psi}$ is purely imaginary, so this part is an infinitesimal change of phase, $\ket{\Psi}\to(1-i\A)\ket{\Psi}$, with the real Berry connection $\A=i\braket{\Psi}{d\Psi}$. A gauge change $\ket{\Psi}\to e^{i\alpha(\lambda)}\ket{\Psi}$ shifts $\A\to\A-d\alpha$, so the connection is not observable locally, just as a vector potential is not. If the phase is chosen so that $\braket{\Psi}{d\Psi}=0$ along the path (parallel transport), the vector returns after one turn as $e^{i\beta}\ket{\Psi(0)}$, with
\begin{equation}
\beta=\oint_C\A=\iint_S\mathcal F,\qquad \mathcal F=d\A=i\,\bra{d\Psi}\wedge\ket{d\Psi},
\label{eq:S-holonomy}
\end{equation}
where the loop integral may be evaluated in any gauge that is single-valued along $C$ and $S$ is any surface bounded by $C$. The holonomy $\beta$ is gauge invariant modulo $2\pi$. It depends only on the loop, not on how fast it is traversed or on the Hamiltonian that drives it: for $\ket{\Psi(t)}=e^{-iHt}\ket{\Psi(0)}$ one has $\A=\langle H\rangle dt$, so $\int\A$ is minus the dynamical phase, and $\beta=\arg\braket{\Psi(0)}{\Psi(T)}+\int\A$ is what remains of the total phase. For an open path the same expression gives the Pancharatnam phase, the path being closed by a geodesic~\cite{Samuel1988,Mukunda1993}. For a spin-$\tfrac12$ whose Bloch vector encloses a solid angle $\Omega_C$, the sphere is the Bloch sphere itself, the curvature is uniform, and $\beta=-\Omega_C/2$.

\begin{figure}[t]
\includegraphics[width=\textwidth]{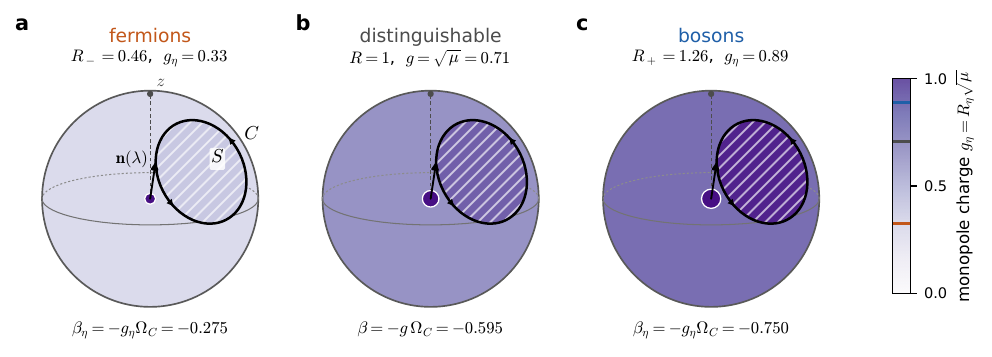}
\caption{Overlap-tuned Berry monopole on the sphere of collective rotations, Eqs.~\eqref{eq:S-monopole}--\eqref{eq:S-monopole-beta}. The rotation $V\otimes V$ carries the pair's spin from $\hat{\bm z}$ to $\bm n(\lambda)$ along the loop $C$, a circle of angular radius $30^\circ$ centered at $\theta=62^\circ$, $\phi=-90^\circ$ ($\Omega_C=0.842$\,sr), for internal overlap $\mu=0.5$ and spatial overlap $x=0.7$. Shading encodes the curvature per unit solid angle, $g_\eta=R_\eta\sqrt{\mu}$, whose three values are marked on the color bar; the central dot is scaled with $g_\eta$. (a)~Fermions, (b)~distinguishable particles, (c)~bosons. The phases below each sphere are exact numerics, obtained by carrying the two-particle state around $C$ in 4000 steps; they agree with $-g_\eta\Omega_C$ to within $3\times10^{-7}$.}
\label{fig:S-monopole}
\end{figure}

For identical particles, the decomposition derived below shows that the ray of the pair is made of two orthogonal sector rays, each with its own connection $\A_\pm=\A[\Sigma_\pm]+\A[\xi_{\pm\eta}]$. The connection of the pair is their weighted average, $\A_\eta=W_+\A_++W_-\A_-$ [Eq.~\eqref{eq:S-conn}], with weights set by the overlaps and the statistics. For collective qubit loops this amounts to a rescaling of the Berry curvature: the pair responds like a spin of length $g_\eta=R_\eta\sqrt\mu$, and spatial indistinguishability multiplies the curvature flux by $R_\eta$. An exact two-particle realization of this picture, on the sphere of collective rotations, closes this section [Eqs.~\eqref{eq:S-monopole}--\eqref{eq:S-monopole-beta} and Fig.~\ref{fig:S-monopole}]; the rescaling law itself is derived in Sec.~\ref{sec:qubits}.

Let $\ket{a}=\ket{\varphi}\ket{u}$, $\ket{b}=\ket{\chi}\ket{v}$, $s=\braket{\varphi}{\chi}$, $m=\braket{u}{v}$, $z=\braket{a}{b}=sm$, $x=|s|^2$, $\mu=|m|^2$. Define the unnormalized vectors $\ket{\tilde\Sigma_\pm}=\tfrac12(\ket{\varphi,\chi}\pm\ket{\chi,\varphi})$ and $\ket{\tilde\xi_\pm}=\tfrac12(\ket{u,v}\pm\ket{v,u})$, with $\|\tilde\Sigma_\pm\|^2=(1\pm x)/2$ and $\|\tilde\xi_\pm\|^2=(1\pm\mu)/2$. Since $\ket{\varphi,\chi}=\tilde\Sigma_++\tilde\Sigma_-$, $\ket{\chi,\varphi}=\tilde\Sigma_+-\tilde\Sigma_-$, and likewise for the internal factors,
\begin{equation}
\ket{a}\ket{b}+\eta\ket{b}\ket{a}=(1+\eta)\big(\tilde\Sigma_+\tilde\xi_++\tilde\Sigma_-\tilde\xi_-\big)+(1-\eta)\big(\tilde\Sigma_+\tilde\xi_-+\tilde\Sigma_-\tilde\xi_+\big)
=2\big(\tilde\Sigma_+\tilde\xi_{\eta}+\tilde\Sigma_-\tilde\xi_{-\eta}\big).
\end{equation}
Normalizing each factor and the whole vector [$\|\ket{a}\ket{b}+\eta\ket{b}\ket{a}\|^2=2(1+\eta x\mu)$] gives Eq.~(2) of the main text with
\begin{equation}
W_+=\frac{(1+x)(1+\eta\mu)}{2(1+\eta x\mu)},\qquad W_-=\frac{(1-x)(1-\eta\mu)}{2(1+\eta x\mu)},\qquad W_++W_-=1 .
\end{equation}
Both coefficients are real and non-negative, so no relative phase enters. Because $\braket{\Sigma_+}{\Sigma_-}=0$ and $\braket{\xi_+}{\xi_-}=0$ identically along any path, the cross terms $\sqrt{W_+W_-}\,\bra{\Sigma_+\xi_\eta}d\ket{\Sigma_-\xi_{-\eta}}$ vanish, and the terms $\sqrt{W_\sigma}\,d\sqrt{W_\sigma}$ are real. Hence
\begin{equation}
\A_\eta=W_+\big(\A[\Sigma_+]+\A[\xi_\eta]\big)+W_-\big(\A[\Sigma_-]+\A[\xi_{-\eta}]\big),
\label{eq:S-conn}
\end{equation}
which is Eq.~(3) of the main text. Writing the sector connections in terms of single-particle quantities reproduces the explicit form
\begin{equation}
\A_\eta=-\,\mathrm{Im}\,\frac{\braket{a}{da}+\braket{b}{db}+\eta\big(z^\ast\braket{a}{db}+z\braket{b}{da}\big)}{1+\eta|z|^2},
\label{eq:S-explicit}
\end{equation}
with $\braket{a}{db}=m\braket{\varphi}{d\chi}+s\braket{u}{dv}$. Under $\ket{\varphi}\to e^{i\alpha_1}\ket{\varphi}$, $\ket{\chi}\to e^{i\alpha_2}\ket{\chi}$, $\ket{u}\to e^{i\alpha_3}\ket{u}$, $\ket{v}\to e^{i\alpha_4}\ket{v}$, all four sector states acquire a common phase, so $\A_\eta\to\A_\eta-d(\alpha_1+\alpha_2+\alpha_3+\alpha_4)$ and closed-loop phases are gauge invariant modulo $2\pi$.

\emph{No-label derivation.} Equation~\eqref{eq:S-explicit} follows in one line from the no-label approach to identical particles~\cite{LoFranco2016,Compagno2018}. In that approach the state of Eq.~(1) of the main text is the two-particle state treated as a whole, $\ket{\Psi_\eta}=\ket{a,b}/\sqrt{\mathcal N}$, without particle labels. The statistics is carried by the two-particle amplitude
\begin{equation}
\braket{1',2'}{1,2}=\braket{1'}{1}\braket{2'}{2}+\eta\braket{1'}{2}\braket{2'}{1},
\label{eq:S-nolabel}
\end{equation}
so that $\ket{1,2}=\eta\ket{2,1}$ and $\mathcal N=\braket{a,b}{a,b}=1+\eta|z|^2=1+\eta x\mu$; the correspondence with Eq.~(1) of the main text is $\ket{1,2}\leftrightarrow(\ket{1}\ket{2}+\eta\ket{2}\ket{1})/\sqrt2$. Since the no-label state is linear in each entry, $d\ket{a,b}=\ket{da,b}+\ket{a,db}$, and Eq.~\eqref{eq:S-nolabel} gives directly
\begin{equation}
\braket{a,b}{d(a,b)}=\braket{a}{da}+\braket{b}{db}+\eta\big(z\braket{b}{da}+z^\ast\braket{a}{db}\big).
\label{eq:S-nolabel-conn}
\end{equation}
Dividing by $\mathcal N$, and noting that the term $-\tfrac12 d\ln\mathcal N$ is real, yields $\A_\eta=-\mathrm{Im}\,\braket{a,b}{d(a,b)}/\mathcal N$, which is Eq.~\eqref{eq:S-explicit}. No (anti)symmetrization operator is used at any step. The exchange term of Eq.~\eqref{eq:S-nolabel-conn}, which carries the whole dependence of the holonomy on spatial indistinguishability, is simply the $\eta$ term of the no-label amplitude~\eqref{eq:S-nolabel} evaluated between the state and its derivative. In this language the geometric phase is controlled by the same exchange amplitude that, under spatially localized operations and classical communication, generates entanglement between identical particles~\cite{LoFranco2018}.

\emph{When the overlap drops out.} Equation~\eqref{eq:S-conn} shows exactly when the overlap dependence cancels: when $\A[\Sigma_+]+\A[\xi_\eta]=\A[\Sigma_-]+\A[\xi_{-\eta}]$ along the path, the weights become irrelevant. Otherwise $x$ and $\eta$ enter the holonomy. Section~\ref{sec:orbital} shows that even a fully symmetric pair of counter-propagating Gaussian packets does \emph{not} satisfy this condition.

\emph{Curvature on the sphere of collective rotations.} The geometric picture becomes exact on the parameter space of collective rotations. Choose the $z$ axis along the spin of the distinguishable pair, $\langle\bm J\rangle_{\rm dist}=\sqrt{\mu}\,\hat{\bm z}$, i.e., with the Bloch vectors of $u$ and $v$ symmetric about $z$, and let each particle undergo $V(\theta,\phi)=e^{-i\phi\sigma_z/2}e^{-i\theta\sigma_y/2}$ on its internal state, so that the pair evolves by $V\otimes V=e^{-i\phi J_z}e^{-i\theta J_y}$, which carries the spin from $\hat{\bm z}$ to the direction $\bm n=(\theta,\phi)$. Away from the poles, each point of the sphere uniquely determines
the ray $V\otimes V\ket{\Psi_\eta}$ through the chosen collective
rotations, which provide a natural gauge for the Berry connection,
while the corresponding curvature is gauge invariant. For a single qubit with Bloch vector $\bm s$, $i\bra{u}V^\dagger dV\ket{u}=\tfrac12\big[(s_z\cos\theta-s_x\sin\theta)\,d\phi+s_y\,d\theta\big]$. Summing over the two particles and using Eq.~(4) of the main text,
\begin{equation}
\A_\eta=g_\eta\cos\theta\,d\phi,\qquad
\mathcal F_\eta=d\A_\eta=-g_\eta\sin\theta\,d\theta\wedge d\phi,\qquad
g_\eta=R_\eta\sqrt{\mu}.
\label{eq:S-monopole}
\end{equation}
The curvature is that of a monopole of charge $g_\eta$ at the center of the sphere, and $\mathcal F_\eta=R_\eta\,\mathcal F_{\rm dist}$ pointwise. A loop $C$ that does not encircle the poles, traversed counterclockwise as seen from outside, returns $V$, and hence the state, to itself, and
\begin{equation}
\beta_\eta=\oint_C\A_\eta=\iint_S\mathcal F_\eta=-g_\eta\,\Omega_C=R_\eta\,\beta_{\rm dist},
\label{eq:S-monopole-beta}
\end{equation}
where $\Omega_C$ is the solid angle of the cap $S$ bounded by $C$. The overlap thus changes the strength of the curvature, not the loop: the same $C$ encloses a flux that fermionic overlap reduces and bosonic overlap enhances (Fig.~\ref{fig:S-monopole}). The charge $g_\eta$ is not quantized. There is no contradiction, because the sphere is not the space of rays: $(\theta,\phi)$ does not fix $V$ at the poles, where a shrinking loop becomes a full collective rotation about $z$ and returns the phase $2\pi g_\eta$. For a circle at polar angle $\theta$ around the pole we find $2\pi g_\eta\cos\theta$, so no Dirac condition applies.

The rotation sphere is a legitimate parameter space because each of its points fixes a ray. The overlaps are different in kind: $x$ and $\mu$ label orbits of one-body unitaries rather than rays, so a curvature over the $(x,\mu)$ plane would depend on an arbitrary choice of states along it, and it vanishes identically for real families. In this work $x$ and $\mu$ are set at preparation and fix the charge $g_\eta$, while the loops are traced by the collective controls.

\section{One-body formulation and $N$ particles}\label{sec:onebody}

The one-body density matrix of $\ket{\Psi_\eta}$ is obtained by tracing out one particle, $\rho^{(1)}=2\,\mathrm{Tr}_2\ket{\Psi_\eta}\!\bra{\Psi_\eta}$ (by permutation symmetry either particle may be traced out; the factor 2 normalizes it to the particle number; equivalently $\rho^{(1)}_{kl}=\bra{\Psi_\eta}c^\dagger_lc_k\ket{\Psi_\eta}$ in second quantization):
\begin{equation}
\rho^{(1)}=\frac{\ket{a}\!\bra{a}+\ket{b}\!\bra{b}+\eta\big(z\ket{a}\!\bra{b}+z^\ast\ket{b}\!\bra{a}\big)}{1+\eta|z|^2}.
\end{equation}
The exchange coherence $\eta z\ket{a}\!\bra{b}$ is present only when the two single-particle states overlap. For a one-body (noninteracting) evolution $V(t)\otimes V(t)$, in which both particles undergo the same single-particle unitary $V$ generated by $h(t)$, the natural-gauge connection is $\A=\langle h\otimes\mathbbm 1+\mathbbm 1\otimes h\rangle\,dt=\mathrm{Tr}[\rho^{(1)}h]\,dt$. Two consequences follow: $\braket{a}{b}$, and hence the total overlap $x\mu$, is conserved; and the overlap enters the geometric phase only through the exchange coherence of $\rho^{(1)}$.

For $N$ particles in single-particle states $\ket{a_1},\dots,\ket{a_N}$ (each a product of an orbital and an internal state), let $\ket{\Phi_\eta}=\sum_{\pi\in S_N}\eta^{\pi}\bigotimes_i\ket{a_{\pi(i)}}$ and let $M_{ij}=\braket{a_i}{a_j}=G^{\rm sp}_{ij}G^{\rm in}_{ij}$ be the Gram matrix, i.e., the Hadamard product of the spatial and internal Gram matrices. Then $\braket{\Phi_\eta}{\Phi_\eta}=N!\,\mathrm{per}_\eta M$, with $\mathrm{per}_+=\mathrm{perm}$ and $\mathrm{per}_-=\det$, and
\begin{equation}
\A_\eta=-\,\mathrm{Im}\,\frac{\sum_{ij}C^{(\eta)}_{ij}K_{ij}}{\mathrm{per}_\eta M},\qquad K_{ij}=\braket{a_i}{da_j},\qquad C^{(\eta)}_{ij}=\frac{\partial\,\mathrm{per}_\eta M}{\partial M_{ij}} .
\label{eq:S-N}
\end{equation}
For fermions this reduces to $\A_-=-\mathrm{Im}\,\mathrm{Tr}(M^{-1}K)$; at $M=\mathbbm{1}$ both reduce to the sum of single-particle connections. Equivalently, for one-body evolutions, $\langle\sum_k h_k\rangle=\sum_{ij}C^{(\eta)}_{ij}\bra{a_i}h\ket{a_j}/\mathrm{per}_\eta M$. 
We checked Eq.~\eqref{eq:S-N} for $N=3$ with random complex orbitals in a three-dimensional spatial space and random internal qubits, all three particles evolving under the same one-body unitary $e^{-iht}$ generated by the test Hamiltonian $h=\tfrac12(0.3\,\sigma_x+\sigma_z)$ on the internal qubit. Since $K_{ij}=-i\bra{a_i}h\ket{a_j}\,dt$ along this evolution, Eq.~\eqref{eq:S-N} predicts the connection rate $\A/dt=\langle\sum_kh_k\rangle_\eta=\sum_{ij}C^{(\eta)}_{ij}\bra{a_i}h\ket{a_j}/\mathrm{per}_\eta M$. For both statistics, this agrees with the expectation value computed from the full (anti)symmetrized three-particle state vector to within $10^{-8}$. The tilted form of $h$ is chosen only to make all off-diagonal elements $\bra{a_i}h\ket{a_j}$ non-zero, so that every cofactor of $\mathrm{per}_\eta M$ enters the test.

\begin{figure}[t]
\includegraphics[width=\textwidth]{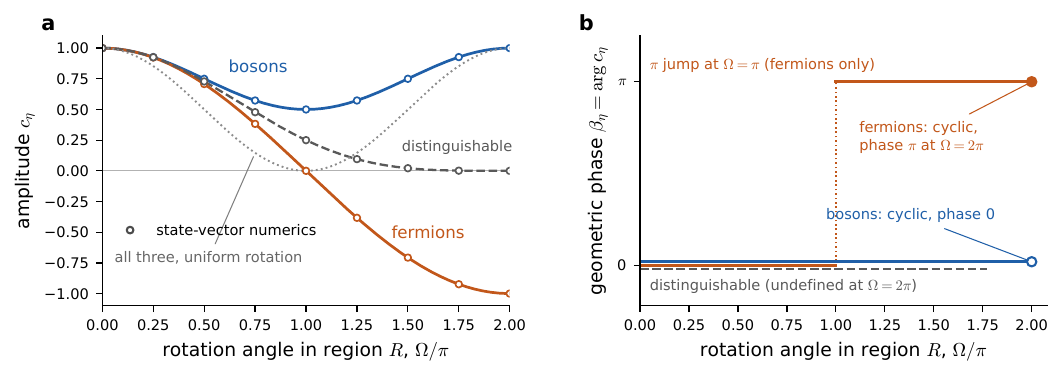}
\caption{Region-resolved overlap. Two identical particles occupy the orthogonal orbitals $(\ket{L}\pm\ket{R})/\sqrt2$, so that the global overlap vanishes, $x=0$, while the region-resolved overlap is $x_R=\tfrac14$; both carry the internal state $\ket{\uparrow}$. Only the internal state in region $R$ is rotated, $U=e^{-i\Omega\sigma_x/2}$. (a) Pancharatnam amplitude $c_\eta$ for bosons, fermions and distinguishable particles (lines: $c_+=\tfrac12(1+C^2)$, $c_-=C$, $c_{\rm dist}=\tfrac14(1+C)^2$, $C=\cos(\Omega/2)$; circles: state-vector numerics). The dotted line, $C^2$, is the common value for the same rotation applied in both regions, under which the three cases cannot be told apart. (b) Geometric phase $\beta_\eta=\arg c_\eta$, the dynamical phase being zero along the path. The fermionic phase jumps by $\pi$ at $\Omega=\pi$; at $\Omega=2\pi$ both identical-particle states are cyclic, with phase $\pi$ for fermions and $0$ for bosons, while the distinguishable phase is undefined because $c_{\rm dist}=0$. Curves are offset slightly for visibility.}
\label{fig:S-region}
\end{figure}

\emph{Noncyclic phases are not one-body quantities.} For one-body evolutions the connection is fixed by $\rho^{(1)}$, but the total phase $\arg\braket{\Psi(0)}{\Psi(T)}$ is not. For orthogonal internal states, $\mu=0$, the single-particle overlap $z=\braket{a}{b}=sm = 0$ (with $s=\braket{\varphi}{\chi}$, $m=\braket{u}{v}$, Sec.~\ref{sec:sector}), and
\begin{equation}
\rho^{(1)}_\eta=\ket{\varphi}\!\bra{\varphi}\otimes\ket{u}\!\bra{u}+\ket{\chi}\!\bra{\chi}\otimes\ket{v}\!\bra{v},\qquad \mathrm{Tr}_{\rm sp}\,\rho^{(1)}_\eta=\mathbbm{1},
\label{eq:S-rho1-mu0}
\end{equation}
identical for $\eta=\pm1$ and for distinguishable particles in the same orbitals, at every $x$. Every one-body expectation value, and hence every dynamical phase of a one-body evolution, is therefore blind to the overlap and to the statistics. For a rotation by $\Omega$ about an axis perpendicular to the (antipodal) Bloch vectors of $u$ and $v$, the Pancharatnam amplitudes are instead
\begin{equation}
c_\eta=1-\tfrac12(1+\eta x)(1-\cos\Omega),\qquad c_{\rm dist}=\bra{u}U_\Omega\ket{u}\bra{v}U_\Omega\ket{v}=\cos^2(\Omega/2).
\end{equation}
Only the bosonic amplitude changes sign, on the line $x=\cot^2(\Omega/2)$; $c_->0$ except at $x=0,\Omega=\pi$, and $c_{\rm dist}\ge0$. A direct computation with random complex orbitals ($x=0.7$, $\Omega=2\pi/3$) gives $c_+=-0.275$, $c_-=0.775$, $c_{\rm dist}=0.25$, while $\|\rho^{(1)}_\pm-\rho^{(1)}_{\rm dist}\|<10^{-15}$. The overlap dependence of the noncyclic geometric phase thus resides entirely in two-body exchange correlations.

\emph{Global versus region-resolved overlap.} For any one-body evolution $V\otimes V$,
\begin{equation}
c_\eta=\frac{\bra{a}V\ket{a}\bra{b}V\ket{b}+\eta\,\bra{a}V\ket{b}\bra{b}V\ket{a}}{1+\eta|z|^2},
\label{eq:S-cgen}
\end{equation}
so the statistics enters only through the exchange term $\bra{a}V\ket{b}$. For an operation acting differently in separated regions $X$, $V=\sum_X\Pi_X\otimes U_X$ with $\Pi_X$ the projector on region $X$, one has
\begin{equation}
\bra{a}V\ket{a}=\sum_X p^{\varphi}_X\bra{u}U_X\ket{u},\qquad \bra{a}V\ket{b}=\sum_X s_X\bra{u}U_X\ket{v},
\label{eq:S-local}
\end{equation}
with $p^{\varphi}_X=\bra{\varphi}\Pi_X\ket{\varphi}$ and region-resolved overlaps $s_X=\bra{\varphi}\Pi_X\ket{\chi}$, $\sum_Xs_X=s$ (and likewise for $b$). Spatially uniform operations ($U_X=U$), considered in the main text, probe only the global overlap $x=|s|^2$; local operations probe the $s_X$ individually, as in spatially localized operations and classical communication~\cite{LoFranco2018}.

Orthogonal orbitals, $x=0$, make the difference between the two cases explicit. (i) \emph{Cyclic holonomies.} Since $z=\braket{a}{b}=0$ is conserved by every one-body unitary, the one-body density matrix carries no exchange coherence along any local evolution, and the connection $\A=\mathrm{Tr}[\rho^{(1)}h]\,dt$ equals that of distinguishable particles. For loops with $V(T)=\pm\mathbbm{1}$ the geometric phase is therefore the distinguishable one, and the rescaling of Eq.~(4) of the main text reduces to $R_\eta=1$. (ii) \emph{Two-body phases.} For two regions with $U_L=\mathbbm{1}$ and $U_R=U$, $s_L=-s_R$ and Eq.~\eqref{eq:S-local} gives the exchange term
\begin{equation}
\bra{a}V\ket{b}\bra{b}V\ket{a}=x_R\,\big(\bra{u}U\ket{v}-m\big)\big(\bra{v}U\ket{u}-m^\ast\big),\qquad x_R=|\bra{\varphi}\Pi_R\ket{\chi}|^2 .
\end{equation}
The region-resolved overlap $x_R$ takes the place of $x$, and the operation contributes only through the change it induces in the internal overlap relative to the untouched region, which no uniform operation can produce. For $\varphi,\chi=(\ket{L}\pm\ket{R})/\sqrt2$ ($x_R=\tfrac14$), $u=v=\ket{\uparrow}$ and $U=e^{-i\Omega\sigma_x/2}$, with $C=\cos(\Omega/2)$,
\begin{equation}
c_+=\tfrac12(1+C^2),\qquad c_-=C,\qquad c_{\rm dist}=\tfrac14(1+C)^2 .
\end{equation}
The fermionic geometric phase jumps by $\pi$ at $\Omega=\pi$, whereas the bosonic and distinguishable ones never change sign [Fig.~\ref{fig:S-region}]. 
At $\Omega=2\pi$, where $U=-\mathbbm{1}$ in region $R$ only, the identical-particle states are cyclic: fermions, forced to one particle per region, acquire the geometric phase $\pi$ ($c_-=-1$, with vanishing dynamical phase since $\langle\sigma_x\rangle=0$ along the path); bosons, bunched into $\ket{LL}-\ket{RR}$, acquire $0$ ($c_+=1$); and distinguishable particles end in an orthogonal state ($c_{\rm dist}=0$). Direct computations confirm Eqs.~\eqref{eq:S-cgen}--\eqref{eq:S-local} for random orbitals with $x=0$ spread over both regions and random local unitaries (agreement $10^{-16}$), and show that for $2\pi$ rotations in both regions ($V(T)=-\mathbbm{1}$) bosons, fermions and distinguishable particles acquire the same geometric phase.

\section{Qubits: the universal rescaling law}\label{sec:qubits}

For a collective evolution $U(t)\otimes U(t)$ acting only on the internal qubits, $\A[\Sigma_\pm]=0$. The singlet satisfies $U\otimes U\ket{\xi_-}=\det U\,\ket{\xi_-}=\ket{\xi_-}$, so $\A[\xi_-]=0$. The internal weight of $\xi_+$ is $w_\eta=W_+$ for bosons and $W_-$ for fermions, i.e.,
\begin{equation}
w_\eta=\frac{(1+\eta x)(1+\mu)}{2(1+\eta x\mu)} .
\end{equation}
For distinguishable particles ($x=0$) $w=(1+\mu)/2$ and $\A[u]+\A[v]=\tfrac12(1+\mu)\A[\xi_+]$. Therefore $\A_\eta=w_\eta\A[\xi_+]=R_\eta(\A[u]+\A[v]) = R_\eta\mathcal{A}_{\rm dist}$ with $R_\eta=2w_\eta/(1+\mu)=(1+\eta x)/(1+\eta x\mu)$, pointwise along any path. For a generator $G=\bm\omega\cdot\bm J$ this is $\langle\bm J\rangle_\eta=R_\eta\langle\bm J\rangle_{\rm dist}$, with $\langle\bm J\rangle_{\rm dist}=(\bm n_u+\bm n_v)/2$ and $|\langle\bm J\rangle_{\rm dist}|^2=(1+\bm n_u\cdot\bm n_v)/2=\mu$.

\emph{Equivalent identity.} Writing the pair expectation of a traceless one-body generator as $\langle G\rangle_\eta=(g_u+g_v+\eta x\,g_{\rm ex})/(1+\eta x\mu)$, with $g_{u}=\bra{u}G\ket{u}$ and $g_{\rm ex}=2\,\mathrm{Re}(m^\ast\bra{u}G\ket{v})$, the singlet condition $\bra{\xi_-}G\otimes\mathbbm{1}+\mathbbm{1}\otimes G\ket{\xi_-}=0$ is equivalent to $g_{\rm ex}=g_u+g_v$, which turns the general expression into $R_\eta(g_u+g_v)$.

\emph{Properties.} $\partial_xR_\eta=\eta(1-\mu)/(1+\eta x\mu)^2$, so $R_+$ grows from $1$ to $2/(1+\mu)$ and $R_-$ falls from $1$ to $0$; ${\rm sgn}(R_\eta-1)=\eta$ for $0<x\le1$, $0\le\mu<1$. For $\mu=1$, $R_\eta=1$; for $\mu=0$ (antipodal Bloch vectors) $\langle\bm J\rangle_{\rm dist}=0$ and the cyclic phase vanishes for every $x$. Numerics for four random instances (spatial dimension 4, a non-Abelian closed $SU(2)$ path with $U(T)=-\mathbbm{1}$, 3001 steps) reproduce $\int\A_\eta=R_\eta\int\mathcal{A}_{\rm dist}$ to $10^{-6}$ and the Bargmann-product geometric phase to $10^{-7}$.

\begin{figure}[t]
\includegraphics[width=\textwidth]{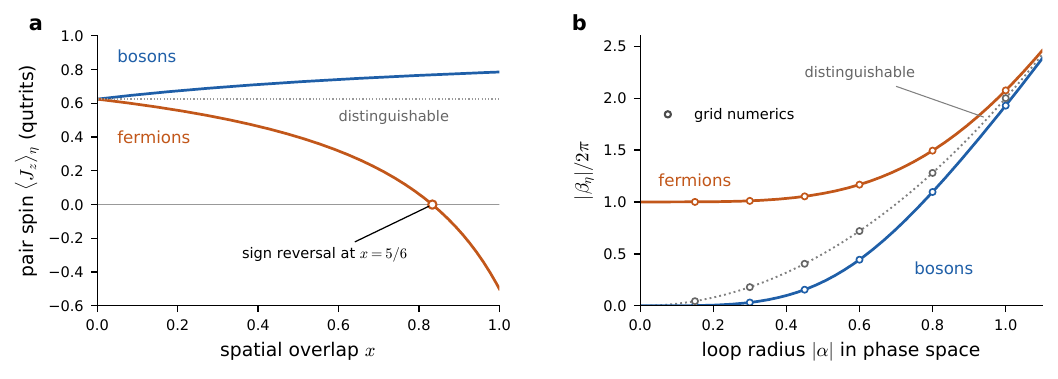}
\caption{(a) Qutrits: pair spin $\langle J_z\rangle_\eta$, which sets the geometric response to collective rotations, for the internal states given in Sec.~\ref{sec:qubits}; the fermionic response reverses sign at $x=5/6$. (b) Orbital loops: counter-propagating Gaussian packets ($\ket{\pm\alpha}$) carried around a circle of radius $|\alpha|$ centred on their coincidence point. Lines: $|\beta_\eta|/2\pi=2|\alpha|^2[\tanh(2|\alpha|^2)]^\eta$ (bosons, fermions) and $2|\alpha|^2$ (distinguishable). Circles: Bargmann-product phases of the wave packets on a 6001-point grid, 800 steps per loop.}
\label{fig:S-qutrit}
\end{figure}

\emph{Qudits.} For $d\ge3$ the antisymmetric internal sector is not invariant under collective unitaries, and $g_{\rm ex}\neq g_u+g_v$ in general. For two spin-1 particles with, in the basis $\{\ket{+1},\ket{0},\ket{-1}\}$ of $J_z$, $u=(\sqrt{3/8},\sqrt{3/8},1/2)$ and $v=(1,1,0)/\sqrt2$, we find $\mu=3/4$, $g_u+g_v=5/8$, $g_{\rm ex}=3/4$ and
\begin{equation}
\langle J_z\rangle_\eta=\frac{5/8+(3/4)\eta x}{1+(3/4)\eta x}.
\end{equation}
The fermionic value vanishes at $x=5/6$ and reaches $-1/2$ at $x=1$. Since a collective rotation by a small angle $\Omega$ about $z$ imprints the geometric phase $-\Omega\langle J_z\rangle$ (with a parallel-transport implementation), the sense of the fermionic holonomy reverses [Fig.~\ref{fig:S-qutrit}(a)]. Brute-force expectation values agree with the formula (e.g., $0.609729$ and $0.473006$ for bosons and fermions at $x=0.149$).

\section{Orbital loops}\label{sec:orbital}

\emph{Counter-propagating Gaussian packets.} Let $\varphi(y)=g(y-d/2)e^{iky/2}$ and $\chi(y)=g(y+d/2)e^{-iky/2}$ with $g(y)=(2\pi\sigma^2)^{-1/4}e^{-y^2/4\sigma^2}$, and take $\sigma=1$. These are coherent states $\ket{\alpha}$ and $\ket{-\alpha}$ with $\alpha=d/4+ik/2$ and real overlap $s=e^{-2|\alpha|^2}$. Using $\bra{\beta}d\ket{\gamma}=\braket{\beta}{\gamma}\,[-\tfrac12(\gamma^\ast d\gamma+\gamma\, d\gamma^\ast)+\beta^\ast d\gamma]$, one finds $\braket{\pm\alpha}{d(\pm\alpha)}=i\,\mathrm{Im}(\alpha^\ast d\alpha)$ and $\bra{\alpha}d\ket{-\alpha}=\bra{-\alpha}d\ket{\alpha}=s\,[-\tfrac12 d|\alpha|^2-\alpha^\ast d\alpha]$. Inserting these into Eq.~\eqref{eq:S-explicit} without internal degrees of freedom,
\begin{equation}
\A_\eta=-2\,\mathrm{Im}(\alpha^\ast d\alpha)\,\frac{1-\eta x}{1+\eta x}=\A_{\rm dist}\,\big[\tanh(2|\alpha|^2)\big]^{\eta},\qquad x=e^{-4|\alpha|^2},
\end{equation}
with $\A_{\rm dist}=-(d\,dk-k\,dd)/4$. For a circle of radius $|\alpha|$ centred on the coincidence point, $\beta_\eta=-4\pi|\alpha|^2[\tanh(2|\alpha|^2)]^\eta$ [Fig.~\ref{fig:S-qutrit}(b)]. Bosons are suppressed, and fermions enhanced, which is the reverse of the internal-loop law because here the loop acts on the spatial sector. As $|\alpha|\to0$ the fermionic connection tends to $-d\theta$ ($\alpha=|\alpha|e^{i\theta}$), a flux of $-2\pi$ concentrated at the Pauli point $\alpha=0$, where the two packets coincide ($x=1$) and the fermionic state vanishes. It is trivial modulo $2\pi$, consistent with the absence of a quantized monopole at the rank-deficient point, but it makes the fermionic phase of finite loops differ from the bosonic and distinguishable ones by a non-integer amount. For an elliptic loop $(d,k)=(1.5+0.8\cos t,\,0.6+0.5\sin t)$ the closed form gives $\beta_{\rm dist}=-0.628319$, $\beta_+=-0.513018$, $\beta_-=-0.203926$. A direct Bargmann-product computation with the wave packets on a grid gives the same values to $10^{-5}$. In particular, this symmetric phase-space family does \emph{not} show a cancellation of the overlap dependence: $\A[\Sigma_+]\neq\A[\Sigma_-]$.

\emph{A packet orbiting its partner.} One particle in $\ket{\alpha}\ket{u}$ and one in the trap ground state $\ket{0}\ket{v}$, evolving under the collective harmonic evolution $e^{-i\theta(\hat n_1+\hat n_2)}$, acquire per period the geometric phase $2\pi\langle\hat n\rangle_\eta$ with $\langle\hat n\rangle_\eta=|\alpha|^2/(1+\eta\mu e^{-|\alpha|^2})$, since $\bra{\alpha}\hat n\ket{0}=0$. For fermions with $\mu=1$ and $|\alpha|\to0$, $\langle\hat n\rangle\to1$: Pauli blocking pushes the orbiting fermion out of the ground state. A 60-level Fock-space computation agrees to $10^{-8}$.

\section{Pancharatnam amplitude, vortex and nodal line}\label{sec:singular}

Choose axes so that $\bar{\bm n}=\hat z$ and the Bloch vectors of $u,v$ lie at polar angle $\theta_0$ with azimuths $0$ and $\pi$:
\begin{equation}
    \ket{u}=C\ket{\uparrow}+S\ket{\downarrow},\quad
    \ket{v}=C\ket{\uparrow}-S\ket{\downarrow},\quad C=\cos(\theta_0/2),\quad S=\sin(\theta_0/2),
\end{equation} 
so that $m=\cos\theta_0$ and $\mu=\cos^2\theta_0$. Any pair of internal states can be brought to this form by a common rotation. Then $\ket{u,v}=C^2\ket{1,1}-S^2\ket{1,-1}-\sqrt2\,CS\ket{0,0}$, so that $\ket{\xi_+}=(C^2\ket{1,1}-S^2\ket{1,-1})/\sqrt{C^4+S^4}$ has no $M=0$ component. Under $U_\Omega=e^{-i\Omega\sigma_z/2}$, $\ket{1,\pm1}\to e^{\mp i\Omega}\ket{1,\pm1}$ and $\ket{0,0}$ is invariant, hence
\begin{equation}
\bra{\xi_+}U_\Omega^{\otimes2}\ket{\xi_+}=\cos\Omega-i\kappa\sin\Omega,\qquad \kappa=\frac{C^4-S^4}{C^4+S^4}=\frac{2\sqrt\mu}{1+\mu},
\end{equation}
and, from Eq.~(2) of the main text, $c_\eta=(1-w_\eta)+w_\eta(\cos\Omega-i\kappa\sin\Omega)$, which is Eq.~(6) of the main text.

\emph{Dynamical-phase-free implementation.} Two $\pi$ rotations about unit axes $\bm m_1,\bm m_2\perp\bar{\bm n}$ compose as $(-i\bm\sigma\cdot\bm m_2)(-i\bm\sigma\cdot\bm m_1)=-e^{-i\Omega\,\bm\sigma\cdot\hat{\bm k}/2}$, a rotation by twice the angle between the axes about $\hat{\bm k}\propto\bm m_1\times\bm m_2=\pm\bar{\bm n}$. The single-particle sign cancels on the pair. During each $\pi$ rotation the pair spin $\langle\bm J\rangle_\eta=R_\eta\sqrt\mu\,\bar{\bm n}(t)$ stays perpendicular to the rotation axis, so $\langle H\rangle=0$ at all times, and $\beta_\eta=\arg c_\eta$. With polarization, a half-wave plate is a $\pi$ rotation about an equatorial axis of the Poincar\'e sphere, and two half-wave plates at relative angle $\vartheta$ rotate by $\Omega=4\vartheta$ about the circular axis~\cite{Bhandari1997}.

\emph{Zeros and winding.} $c_\eta=0$ requires $\kappa\sin\Omega=0$ and $1-w_\eta(1-\cos\Omega)=0$. (i) For $\mu>0$ this forces $\Omega=\pi$ and $w_\eta=1/2$. For fermions, $w_-=1/2$ gives $(1-x)(1+\mu)=1-x\mu$, i.e., $x=\mu$; for bosons $w_+\ge(1+\mu)/2>1/2$, so there is no zero. Near the fermionic zero, with $\Omega=\pi+\delta$,
\begin{equation}
c_-\simeq\frac{x-\mu}{1-\mu^2}+\frac{i\kappa}{2}\,\delta,
\end{equation}
a simple zero with winding number $+1$ for a counter-clockwise loop in the $(x,\Omega)$ plane, confirmed numerically for $\mu=0.2,0.4,0.7$ (winding $+1.000$ for fermions, $0.000$ for bosons). (ii) For $\mu=0$, $\kappa=0$, $c_\eta$ is real, and $c_\eta=0$ on the line $\cos\Omega=-(1-\eta x)/(1+\eta x)$, which for bosons is $x=\cot^2(\Omega/2)$ with $\Omega\in[\pi/2,\pi]$; for fermions it exists only at $x=0$. The amplitude is real because for $\mu=0$ the state $\xi_+=(\ket{1,1}-\ket{1,-1})/\sqrt2$ has equal weights on $M=\pm1$ along the rotation axis, so that $\bra{\xi_+}U_\Omega^{\otimes2}\ket{\xi_+}=\cos\Omega$. Any deformation of the protocol that keeps these weights equal, i.e., keeps $\langle J_{\bar n}\rangle=0$, preserves the nodal line; a small imbalance turns it into the steep but smooth phase winding of Fig.~2(b) of the main text.

\emph{Swap and rapidities.} At $\Omega=\pi$, $c_\eta=1-2w_\eta=-(w_\eta-(1-w_\eta))=-\langle\mathcal S_{\rm in}\rangle$, with $\mathcal S_{\rm in}$ the swap of the internal states. Since $\tanh(A+B)=(\tanh A+\tanh B)/(1+\tanh A\tanh B)$, $c_\eta(x,\pi)=-\tanh(\mathrm{artanh}\,\mu+\eta\,\mathrm{artanh}\,x)$. For distinguishable particles this reduces to $-\mu$, the swap-test value.

Closed form and brute-force numerics agree to machine precision ($<6\times10^{-16}$) for random complex orbitals and qubits at $\Omega=1.3$ and $\Omega=\pi$.

\section{Fisher information}\label{sec:fisher}

\emph{Overlap estimation.} After tracing the unresolved spatial (temporal) degrees of freedom, the internal state is $\rho_{\rm in}=w_\eta\ket{\xi_+}\!\bra{\xi_+}+(1-w_\eta)\ket{\xi_-}\!\bra{\xi_-}$, with $\xi_\pm$ independent of $x$. Its quantum Fisher information~\cite{Braunstein1994,Paris2009} is $F_Q=(\partial_xw_\eta)^2/[w_\eta(1-w_\eta)]$. Using $\partial_xw_\eta=\eta(1-\mu^2)/[2(1+\eta x\mu)^2]$ and $w_\eta(1-w_\eta)=(1-x^2)(1-\mu^2)/[4(1+\eta x\mu)^2]$,
\begin{equation}
F_Q=\frac{1-\mu^2}{(1-x^2)(1+\eta x\mu)^2}.
\end{equation}
The two-outcome interferometric readout of $c_\eta(x,\pi)$, with outcome probabilities $(1\pm c)/2$, gives $F=(\partial_xc)^2/(1-c^2)$, which equals $F_Q$ (numerically, e.g., $27.70083$ for $\eta=-1$, $\mu=x=0.9$, against $5.26316$ for HOM). For fermions, $F_Q$ is maximized over $\mu$ at $\mu=x$, where $F_Q=(1-x^2)^{-2}$; for bosons, the maximum is at $\mu=0$, where $F_Q=(1-x^2)^{-1}$.

\emph{Divergence at $x\to1$.} Every readout above contains the factor $(1-x^2)^{-1}$, which diverges at full overlap for both statistics and for HOM interference alike. This is a boundary effect of the parametrization, not infinite precision. Near $x=1$ one outcome becomes rare, with probability $\propto1-x$ [e.g., $(1-x)/2$ for HOM coincidences], so each such event is highly informative about how close $x$ is to $1$. The Cram\'er--Rao bound $\delta x\ge(NF_x)^{-1/2}=[(1-x^2)/N]^{1/2}$ then gives an absolute error on $x$ that vanishes as $x\to1$, while the relative error on the distinguishability $\epsilon=1-x$, $\delta\epsilon/\epsilon\simeq(2/N\epsilon)^{1/2}$, grows: $N\gtrsim1/\epsilon$ pairs are needed to resolve $\epsilon$. In the variable $\vartheta=\arccos x$ the HOM information is constant, $F_\vartheta=F_x(1-x^2)=1$, and the statistical length $\int_0^1\sqrt{F_x}\,dx=\pi/2$ is finite. Any background probability $b$ in the rare outcome (dark counts, residual distinguishability in unmonitored modes) caps the information at $F_x\simeq1/(4b)$. Bosons never exceed the HOM value, since $F_+$ is maximal at $\mu=0$, where it equals $(1-x^2)^{-1}$; fermions at fixed $\mu$ exceed it by at most $(1+\mu)/(1-\mu)$. Only the antisymmetric pair with $\mu=x$ gains the additional, diverging factor $(1-x^2)^{-1}$, which comes from the vanishing norm $1-x\mu$ and is removed by the heralding probability, as shown next.

\emph{Heralding bound.} Two independently emitted photons enter orthogonal input modes, so their visible single-particle states $\ket{1,u}$ and $\ket{2,v}$ are orthogonal. Tracing the hidden temporal modes gives $\rho_{\rm vis}=\tfrac12(1+x)\ket{S}\!\bra{S}+\tfrac12(1-x)\ket{A}\!\bra{A}$, with $\ket{S},\ket{A}$ the symmetric and antisymmetric combinations of $\ket{1,u}\ket{2,v}$ and $\ket{2,v}\ket{1,u}$, fixed and independent of $x$. Its quantum Fisher information is $(1-x^2)^{-1}$, an upper bound for every measurement that does not resolve the hidden modes; HOM interference attains it. Heralding an overlapping pair by bunching or antibunching at a beam splitter, followed by the sector-resolving geometric readout, gives the four outcome probabilities $\tfrac14(1+x)(1+\mu)$, $\tfrac14(1-x)(1-\mu)$, $\tfrac14(1-x)(1+\mu)$, $\tfrac14(1+x)(1-\mu)$, whose classical Fisher information is exactly $(1-x^2)^{-1}$ for every $\mu$. The enhancement of Eq.~(9) of the main text is therefore per heralded (or otherwise available) overlapping pair.

\emph{Rotation sensing.} For a rotation about $\bar{\bm n}$, $F_\Omega=4\,\mathrm{Var}(J_{\bar n})$. Since $\xi_+$ has only $M=\pm1$ components, $\langle J_{\bar n}^2\rangle_{\xi_+}=1$ and $\langle J_{\bar n}\rangle_{\xi_+}=\kappa$, while the singlet contributes nothing. Hence $F_\Omega=4w_\eta(1-w_\eta\kappa^2)$, and $F_\Omega=2(1+\eta x)$ for $\mu=0$. Product states of two qubits have $F_\Omega\le2$, and the two-particle maximum is $4$.

\section{Photonic implementation}\label{sec:photonic}

\emph{Mach--Zehnder readout.} With both photons in input port 1, beam splitters $B=\tfrac1{\sqrt2}\begin{pmatrix}1&1\\1&-1\end{pmatrix}$, and the rotator $U$ and phase $e^{i\phi}$ in arm 1, the single-particle amplitude from port 1 to output $c$ is the operator $T_c=\tfrac12(e^{i\phi}U+\mathbbm{1})$ on polarization (identity on time). The probability of both photons in $c$ is $P_{cc}=\|T_c\otimes T_c\ket{\Psi_\eta}\|^2$, with
\begin{equation}
T_c\otimes T_c=\tfrac14\big[e^{2i\phi}\,U\otimes U+e^{i\phi}(U\otimes\mathbbm{1}+\mathbbm{1}\otimes U)+\mathbbm{1}\big],
\end{equation}
so the only $e^{\pm2i\phi}$ terms are $\tfrac1{16}(c_\eta e^{2i\phi}+{\rm c.c.})$, i.e., $P_{cc}\ni\tfrac18\,{\rm Re}[c_\eta e^{2i\phi}]$. A first-quantized simulation (path $\otimes$ time $\otimes$ polarization) confirms that the $2\phi$ Fourier coefficient equals $c_\eta/16$ to machine precision for both statistics. Photon-number resolution at $c$ (or a pseudo-number-resolving fibre splitter) is required.

\emph{Overlap control and mixed hidden states.} For Gaussian temporal envelopes of rms duration $\sigma_t$ and relative delay $\tau$, $x(\tau)=e^{-\tau^2/4\sigma_t^2}$. When $\mu=0$ the normalization $1+\eta x\mu=1$ is independent of $x$, so $c_\eta$ is linear in $x$; for mixed hidden states $c_\eta$ is then the average over the mixture, and $x$ is the mean overlap $\mathrm{Tr}(\rho_\varphi\rho_\chi)$. This makes the nodal-line estimator applicable to realistic sources.
A miscalibration $\delta\Omega$ of the rotator shifts the estimate by $\delta x=\cot(\Omega^\ast/2)\csc^2(\Omega^\ast/2)\,\delta\Omega$.

\emph{Fermionic sector.} Photons with polarizations $u,v$ and hidden states $\varphi,\chi$ entering the two ports of a 50:50 beam splitter give $\tfrac12(c^\dagger_{\varphi u}+d^\dagger_{\varphi u})(c^\dagger_{\chi v}-d^\dagger_{\chi v})\ket0$. The antibunched component, of probability $(1-x\mu)/2$, is proportional to $c^\dagger_{\chi v}d^\dagger_{\varphi u}-c^\dagger_{\varphi u}d^\dagger_{\chi v}$: the photons are in distinct paths, and their (time, polarization) state is the antisymmetric state $\ket{\Psi_-}$ of Eq.~(1) of the main text. The bunched component heralds $\ket{\Psi_+}$. Identical half-wave-plate pairs in $c$ and $d$ implement $U\otimes U$. At $\Omega=\pi$, $U_\pi\otimes U_\pi=-\sigma_{\bar n}\otimes\sigma_{\bar n}$, so $c_-(x,\pi)$ is read from coincidence polarization correlations along $\bar{\bm n}$; at general $\Omega$, two Franson-type interferometers return amplitude and phase from the component of the coincidence rate oscillating with the sum of their phases~\cite{Loredo2014}.

\section{Summary of numerical checks}

\begin{table}[h]
\begin{tabular}{lll}
\hline\hline
Quantity & Method & Agreement\\
\hline
Eq.~(4), non-Abelian loop & state-vector evolution, 3001 steps & $10^{-6}$ (connection), $10^{-7}$ (phase)\\
Monopole law, Eq.~\eqref{eq:S-monopole-beta}, Fig.~\ref{fig:S-monopole} & state-vector evolution, 4000 steps & $3\times10^{-7}$\\
Fig.~1(b) markers & state-vector evolution, 1201 steps & $7\times10^{-6}$\\
Eq.~(6), Eq.~(7) & random complex states & $<6\times10^{-16}$\\
Vortex winding & phase unwrapping on a circle of radius $0.05$ & $+1.000$ (F), $0.000$ (B)\\
Eq.~(9) & finite differences & $10^{-5}$\\
$N=3$ Gram formula, Eq.~\eqref{eq:S-N} & full symmetrization & $10^{-8}$\\
Qutrit formula & full symmetrization & $10^{-6}$\\
Orbital loops & grid wave packets (6001 points) & $2\times10^{-4}$ (mod $2\pi$)\\
MZ readout coefficient & first-quantized simulation & machine precision\\
$\rho^{(1)}$ blindness at $\mu=0$, Eq.~\eqref{eq:S-rho1-mu0} & full symmetrization & $<10^{-15}$\\
Region-resolved overlap at $x=0$, Fig.~\ref{fig:S-region} & full symmetrization & $2\times10^{-16}$\\
\hline\hline
\end{tabular}
\caption{Numerical checks of the analytical results.}
\end{table}

\end{document}